\documentclass[twocolumn]{aastex701}
\usepackage{xspace}
\usepackage{amsmath}
\usepackage{mhchem}
\usepackage{bm}
\usepackage[export]{adjustbox}

\newcommand{\Gaia}{Gaia\xspace}

\newcommand{\Mjup}{\ensuremath{M_\mathrm{Jup}}\xspace}

\newcommand{\Msun}{\ensuremath{M_\odot}\xspace}

\newcommand{\zhat}{\ensuremath{\hat{z}}\xspace}
\newcommand{\gold}{\textsc{gold}\xspace}
\newcommand{\sign}{\ensuremath{\mathrm{sgn}}}
\shorttitle{Planet vs Brown Dwarf Alignment in Wide Binaries}
\shortauthors{Samuel W. Yee}

\begin{document}

\title{Long-Period Giant Planet are Preferentially Orbit-Aligned with Wide Stellar Companions, but Brown Dwarfs are Not}

\author[0000-0001-7961-3907]{Samuel~W.~Yee}
\altaffiliation{51 Pegasi b Fellow}
\affiliation{Department of Physics \& Astronomy, University of California Los Angeles, Los Angeles, CA 90095, USA}
\email[show]{syee@astro.ucla.edu}

\begin{abstract}

Giant planets and brown dwarfs appear to differ in their orbital eccentricities and host star metallicities, and are also separated by the ``brown dwarf desert'', pointing to distinct formation histories.
I examine whether this difference extends to their orbital alignments with wide (projected separation $s = 100$--5000~AU) stellar companions.
Using the \gold sample of systems with astrometric orbits from Gaia DR4 that are also in wide stellar binaries, I find that 66/92 (72\%) of planetary-mass companions orbit in the same sense as the outer orbit, a significant ($p < 2\times10^{-5}$) departure from the isotropic expectation. Above a threshold mass of $\sim 15\,\Mjup$, brown dwarfs show no such preference, similar to stellar triples with comparable inner and outer separations.
A hierarchical mixture model for the mutual inclination distributions, based on an independent fit to \Gaia DR4 epoch astrometry, finds $\gtrsim30\%$ of planet-hosting wide binary systems in an aligned component with characteristic width $\sigma_\psi = 10$--30$^\circ$. 
This dichotomy in orbital alignments between giant planet and brown dwarf systems supports the picture that brown dwarfs form more like stars than giant planets, through turbulent fragmentation, and provides a new signature for distinguishing these two populations.
\end{abstract}


\section{Introduction}

Giant planets, brown dwarfs, and low-mass stars have traditionally been divided in mass according to their ability to burn deuterium or hydrogen.
These objects are also thought to form in different ways, with giant planets assembled in protoplanetary disks through core accretion, while more massive stellar companions likely form through fragmentation of the protostellar core or a massive disk. 
The outcomes of these formation pathways likely overlap in mass and do not necessarily map cleanly onto the thresholds set by nuclear fusion \citep[e.g.,][]{Chabrier2014}, so whether brown dwarfs, with their intermediate masses, formed more like stars or planets remains unclear.

These companions should retain imprints of their formation histories in their demographic properties.
Recent studies have shown that the distribution of their orbital eccentricities and host star metallicities undergoes a transition at companion masses 20--25\,\Mjup or mass ratios of 1.5--2\%, also coinciding with the drop in their intrinsic occurrence rates known as the ``brown dwarf desert'' \citep[e.g.,][]{Giacalone2026,vanZandt2026a,Thompson2026a,GaiaDR4_GoldSample_Segransan2026,Bowler2026}.
This is somewhat lower than previous work that placed these thresholds closer to 40--50\,\Mjup \citep[e.g.,][]{Ma2014}, and would suggest that most brown dwarfs formed more like stars, rather than like planets.

Another architectural feature that may provide a signature of how giant planets and brown dwarfs form is their mutual inclinations with wide binary companions.
While close stellar binaries with separations of $\lesssim 50$~AU are known to suppress planet formation, wider binaries appear to host planets as frequently as single stars \citep[e.g.,][]{Kraus2016,Moe2021a,Hirsch2021a}.
Transiting planets in such wide binary systems appear to have orbits that are frequently well-aligned with the outer binary orbit \citep{Dupuy2022,Behmard2022,Christian2022,Rice2024,Christian2025}, in stark contrast to wide hierarchical systems comprising three stars, whose inner and outer orbits show an isotropic mutual inclination distribution \citep[e.g.,][]{Tokovinin2017,Shariat2025}.
Recently, \citet{Reynolds2023} and \citet{Hsieh2026} found that protoplanetary disks in wide binaries tend to be aligned with each other, suggesting large-scale angular momentum coherence in planet-hosting binary systems.

The previous studies that investigated alignments between planetary and outer binary orbits focused on transiting planets, since those planets must orbit edge-on, enabling constraints on the minimum mutual inclination between orbits.
However, the transit bias limits those studies to planets with short orbital periods, and since the orientation of the transiting planet's orbit normal in the sky plane is unknown, the true mutual inclination cannot be measured for any individual system.
Furthermore, short-period giant planets likely migrated from long distances and may have had their inclinations significantly modified during this process, erasing their original mutual inclination distributions.
Indeed, \citet{Christian2025} found that hot Jupiters do not follow the same trend toward alignment with their wide binaries as do smaller transiting planets.

Recently, the ESA \Gaia mission released a catalog of giant planet, brown dwarf, and stellar companions detected by its astrometric survey \citep{GaiaDR4_Brown2026,GaiaDR4_AstrometricExoplanets_Sahlmann2026}.
These objects orbit at distances of 1--4~AU, where giant planets are thought to form, so their orbital architectures are more likely to be an \textit{in-situ} relic of formation.
Furthermore, the orbital solutions from the epoch astrometry measurements in principle provide the full 3D geometry of the orbit (except for a 180$^\circ$ degeneracy in the line of nodes), so mutual inclinations with a wide binary orbit can be better constrained than for transiting planets.

In this Letter, I measure the orbital orientations of giant planets, brown dwarfs and low-mass stars detected astrometrically, relative to their wide stellar companions. I first perform a simple test comparing the rotation sense of both orbits (\S\ref{sec:rotation_sense}), and then use a hierarchical model to infer the mutual inclination distribution from independent fits to the \Gaia DR4 epoch astrometry of these systems (\S\ref{sec:inclination_distribution}).
Both tests demonstrate that the orbits of giant planets on few-AU orbits are preferentially aligned with their outer stellar binaries, whereas the orbits of brown dwarfs are isotropic relative to the outer orbit, similar to that of stellar triple systems.
The fraction of aligned systems increases below inner companion masses $\sim 15$\,\Mjup, corroborating the picture that this threshold divides planets and brown dwarfs by formation history.

\section{Sample Selection} \label{sec:selection}

I begin with the ``\gold'' sample of stars hosting astrometric companions from \citet{GaiaDR4_GoldSample_Segransan2026}.
These host stars span spectral types G9--M1.5, where stars hosting low-mass, dark companions can be cleanly separated from those that have luminous, near-equal-mass stellar companions that give rise to similarly small photocenter orbits. 
Specifically, \citet{GaiaDR4_GoldSample_Segransan2026} calibrated a probabilistic classification to separate single and overluminous host stars based on their position in the color-magnitude diagram, accounting for host star metallicity.
The \gold sample includes only companions with a high probability of being dark objects ($p_\mathrm{dark} > 0.9$), such that the astrometric orbit corresponds to the orbit of the luminous primary star, allowing the companion mass to be measured.
The astrometric companions in this sample are also restricted to orbital periods between 300 and 3{,}000 days, and masses $m_2 < 120\,\Mjup$.

From the 1800 systems in the \gold sample, I then selected those that also have a resolved stellar companion.
I applied the following cuts, following a scheme patterned after that used by \citet{GaiaEDR3_Binaries_El-Badry2021} to construct a catalog of wide stellar binaries from \Gaia EDR3:
\begin{enumerate}
    \item Projected separation $s \equiv \theta/\varpi < 5{,}000$~AU.
    \item Parallaxes consistent within 6$\sigma$ for companions with angular separations $<4''$, and within 3$\sigma$ for separations $>4''$, using the formal catalog uncertainties.
    \begin{equation}
    |\varpi_j-\varpi_1| < b\,\sqrt{\sigma_{\varpi,j}^2+\sigma_{\varpi,1}^2},\qquad b=\begin{cases}3 & \theta>4''\\ 6 & \theta<4''\end{cases}.
  \end{equation}
  \item Proper motion consistent with a bound orbit, requiring the projected relative velocity $v_\perp \equiv \Delta\mu/\varpi$ to be below the escape velocity within 2$\sigma_{v_\perp}$:

  \begin{equation}
      v_\perp -  \sqrt{\frac{2GM_\mathrm{tot}}{s}} < 2\sigma_{v_\perp}.
  \end{equation}
  Since the projected separation $s$ is always less than the true separation, this test only rejects pairs that would be unbound regardless of the projection geometry.
  To compute $M_\mathrm{tot} = m_1 + m_3$, $m_1$ is taken from the \texttt{nss\_masses} table (the mass of the dark companion, $m_2$, is neglected). For the wide stellar companion mass $m_3$, I used the \Gaia \texttt{FLAME} mass \citep{GaiaDR4_FLAME_Creevey2026} when available, otherwise I calculated a mass by interpolating the main sequence $M_G$-mass table of \citet{PecautMamajek2013}. If the companion was flagged as a white dwarf, a mass of $0.6\,\Msun$ was assigned.
  
  \item Reliable astrometry, excluding companion stars with the \texttt{unreliable\_astrometry} flag.
  \item Host stars that matched to more than one wide companion in the above cuts were also excluded.
\end{enumerate}

These cuts left 250 total \gold astrometric hosts with wide stellar binary companions. 
To empirically estimate the chance alignment rate, I performed a ``shifted catalog'' test \citep{Lepine2007,GaiaEDR3_Binaries_El-Badry2021} by shifting the 1800 \gold hosts by 1$^\circ$ in declination, then selecting potential companions according to the same procedure as above.
Any selected companion stars would thus be chance alignments.
For the shifted catalog, no companions within $s < 5{,}000$~AU survived all five of the cuts listed above, providing confidence that there are few chance alignments in the real wide binary catalog at these projected separations.

I also cross-matched this list of binary \gold hosts with the binary catalog of \citet{GaiaEDR3_Binaries_El-Badry2021}, who calibrated a chance alignment statistic $\mathcal{R}$ using a much larger sample.
80\% (199/250) of the selected binaries are in their catalog, with all having chance alignment statistics $\mathcal{R} < 0.1$, and all but two having $\mathcal{R} < 0.01$, corroborating the low chance alignment contamination expected in our sample.
Of the 51 binaries not present in the catalog of \citet{GaiaEDR3_Binaries_El-Badry2021}, I found that 19 of the identified companion stars either did not appear or had unreliable astrometry in \Gaia EDR3, but do have usable parallaxes and proper motions in \Gaia DR4, likely due to the longer observation baseline.
In the remaining 32 cases, the astrometric host star's parallax or proper motion measurements changed significantly between \Gaia EDR3 and DR4.
This is likely attributable to the fact that \Gaia EDR3 modeled the astrometry assuming single stars, so the reflex motion induced by the few-AU companion may have biased those measurements.
In this work, I used measurements from the \texttt{nss\_two\_body\_orbit} tables, which are derived from a joint fit of the standard astrometric model with an orbital solution \citep{GaiaDR4_AstrometricExoplanets_Sahlmann2026}, so the parallax and proper motion measurements represent those of the center-of-mass of the inner binary.
For similar reasons, I did not use the astrometric measurements from the \texttt{nss\_resolved\_pairs} table produced for pairs of stars separated by $<4''$ \citep{GaiaDR4_ResolvedPairs_Dsilva2026}, which also do not account for the astrometric orbit of the dark companion.

\begin{figure}
    \centering
    \includegraphics[width=\linewidth]{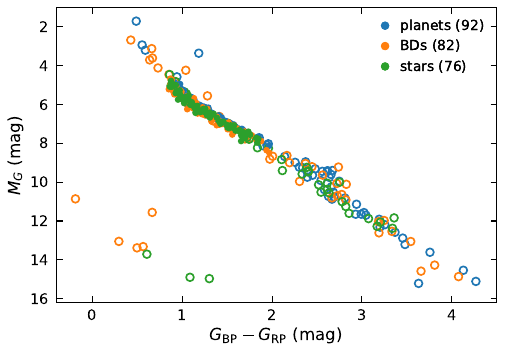}
    \includegraphics[width=\linewidth]{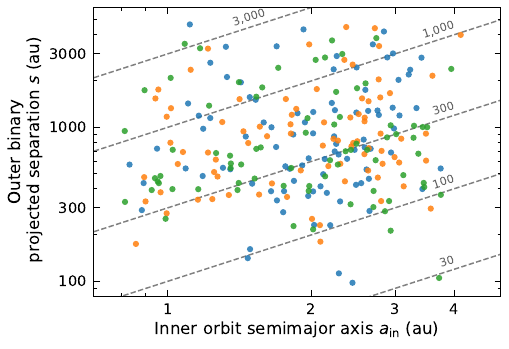}
    \caption{Top: Color-magnitude diagram of selected hosts (solid circles) and their wide stellar companions (open circles). Only companions that do not show contamination in the $G_\mathrm{BP}-G_\mathrm{RP}$ colors are plotted here.
    The \gold astrometric host stars are limited to the spectral range G9--M1.5, and are typically the more massive of the pair.
    Bottom: Projected separation of the outer orbit compared with the inner orbit semimajor axis. Diagonal dashed lines show contours of constant $s_\mathrm{out}/a_\mathrm{in}$.}
    \label{fig:sample}
\end{figure}

Within the catalog of 250 \gold astrometric hosts in wide binaries, 92 host inner dark companions with planetary masses $m_2 < 13\,\Mjup$, 82 host brown dwarfs ($13\,\Mjup < m_2 < 80\,\Mjup$), and 76 have low-mass stellar companions ($80\,\Mjup < m_2 < 120\,\Mjup$).
Their wide stellar companions span a range of separations, from $1\farcs5$ to $65''$, with a median of $6''$. 
In the majority of cases (215/250), the astrometric host star is the brighter of the wide pair.
Figure \ref{fig:sample} shows the color-magnitude diagram of the selected hosts and their companions, as well as the distribution of their projected separations and inner orbit semimajor axes.

\section{A Rotation-Sense Test} \label{sec:rotation_sense}

The first-order question one may ask about the alignment of the two orbits in these systems is whether they have the same sense of rotation.
Previous authors \citep[e.g.,][]{Sterzik2002,Tokovinin2022} have defined the ``sign correlation'' statistic
\begin{equation}
    C = \frac{n_+ - n_-}{n_+ + n_-},
\end{equation}
where $n_+$ is the number of co-rotating systems, and $n_-$ the number of counter-rotating systems. 
If inner and outer orbits are decoupled in their orientation, $C = 0$.

Concretely, I use the right-handed frame $(\hat{\bm{N}}, \hat{\bm{E}}, \hat{z})$, such that \zhat is pointing to the observer.
For an orbit with normal vector in the direction $\hat{\bm{h}} \equiv \bm{r}\times\bm{v} / |\bm{r}\times\bm{v}|$, the sense of rotation in the sky plane is characterized by 
\begin{equation}\label{eq:hz}
    h_z = r_N v_E - r_E v_N, 
\end{equation}
with a counter-clockwise orbit having $h_z > 0$.
We are thus interested in the product of $\mathrm{sgn}(h_{z,\mathrm{inner}}) \cdot \mathrm{sgn}(h_{z,\mathrm{outer}})$, which is positive for co-rotating orbits, and negative for counter-rotating ones.

For the wide outer orbit, I computed $h_z$ using the \Gaia DR4 relative separation and proper motion measurements directly in Equation (\ref{eq:hz}).
For the inner system with a resolved astrometric orbit, we could in principle simply take $\sign(\cos{i})$ produced from the orbit fits by the \Gaia exoplanet pipeline, as reported in the \texttt{nss\_two\_body\_orbit} table \citep{GaiaDR4_AstrometricExoplanets_Sahlmann2026}.
However, to better account for the uncertainties and covariances between orbital fit parameters, I chose to compute $\sign(h_{z,\mathrm{inner}})$ from the Thiele-Innes elements $(A, B, F, G)$.
The photocenter orbit in the sky plane is:
\begin{equation} \label{eq:photocenter_orbit}
    \bm{r}_\perp = \begin{pmatrix} r_N \\ r_E \end{pmatrix} =
    \begin{pmatrix}
        A & F \\ B & G
    \end{pmatrix}
    \begin{pmatrix}
        X \\ Y
    \end{pmatrix}, 
\end{equation}
where $X = \cos{E} - e$, $Y = \sqrt{1-e^2}\sin{E}$.
Taking the time derivative and inserting into equation (\ref{eq:hz}),
\begin{equation} \label{eq:hz_thiele}
    h_{z,\mathrm{inner}} = (AG - BF)(X\dot{Y} - Y\dot{X}).
\end{equation}
But $(X\dot{Y} - Y\dot{X}) = \sqrt{1 - e^2} \dot{E} (1 - e\cos{E}) > 0$, so
\begin{equation} \label{eq:sign_hz_thiele}
    \sign(h_{z,\mathrm{inner}}) = \sign(AG - BF).
\end{equation}
In all cases, $\sign(h_{z,\mathrm{inner}})$ computed in this way agreed with $\sign(\cos{i})$ from the Campbell orbital elements provided in the \texttt{nss\_two\_body\_orbit} table.

For each of the 250 \gold systems in our sample, I drew $2\times10^5$ samples of $(\mu_{\alpha^*,1}, \mu_{\delta, 1}, A, B, F, G)$ for the astrometric host and inner orbit from a 6-D Gaussian, using the covariance matrix provided in the \Gaia DR4 catalogs. I also drew the same number of samples for the wide stellar companion's proper motion components $(\mu_{\alpha^*,3}, \mu_{\delta, 3})$ from a 2-D Gaussian, independently from the astrometric host.
Any uncertainties in the relative positions of the two stars were neglected, because these are much smaller than the uncertainty in the other quantities.
I used these samples to compute $\mathrm{sgn}(h_{z,\mathrm{inner}})$, $\mathrm{sgn}(h_{z,\mathrm{outer}})$, and their product, thus obtaining a posterior probability distribution for each that correctly accounts for the covariances in the orbital and proper motion parameters.
In practice, the sense of rotation for each orbit is very well-determined, even for astrometric orbits detected at low S/N, with degeneracies arising only for cases where one or both of the orbits are very close to edge-on (see, e.g., Figure \ref{fig:example_fits} in Appendix \ref{app:example_fits}).
In $>80\%$ of cases (206/250 systems), $>95\%$ of the posterior samples for the product $\mathrm{sgn}(h_{z,\mathrm{inner}}) \cdot \mathrm{sgn}(h_{z,\mathrm{outer}})$ have the same sign.

\begin{figure}
    \centering
    \includegraphics[width=\linewidth]{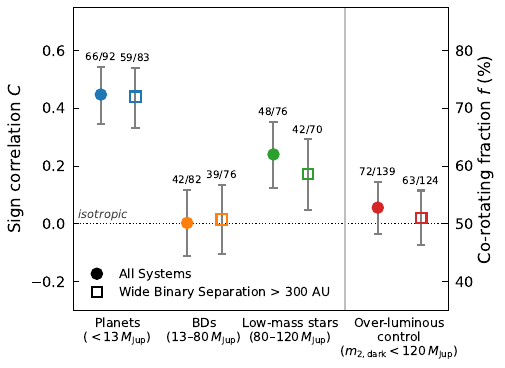}
    \caption{The sign correlation statistic $C$ between the orientation of the inner astrometric orbit and the outer orbit for inner companions that are planets, brown dwarfs, or low-mass stars. 
    Planetary-mass inner companions show a highly significant excess of co-rotating systems, whereas brown dwarfs are consistent with isotropy ($C = 0$).
    Solid circles show all wide stellar systems from the \gold sample, while the open squares are restricted to systems where the outer orbit has a projected separation $s > 300$~AU.}
    \label{fig:corotation_classes}
\end{figure}

Counting the number of co-rotating and counter-rotating systems, I find that 66/92 (71.7\%) of \gold astrometric hosts with planets $M_{2} < 13\,\Mjup$ are co-rotating, compared with 42/82 (51.2\%) of systems containing a brown dwarf ($13\,\Mjup < M_{2} < 80\,\Mjup$) and 48/76 (63.2\%) of systems with low-mass stellar companions ($80\,\Mjup < M_{2} < 120\,\Mjup$).
The posterior probability distribution for the sign correlation statistic for each population can be inferred from the likelihood 
\begin{equation} \label{eq:c_likelihood}
\mathcal{L}(C) = \prod_k \frac{1}{2}\left[1 + C(2p_k - 1)\right],
\end{equation} where $p_k$ is the probability that system $k$ is co-rotating, estimated from our Monte Carlo sampling of the astrometric measurements. I also assumed a uniform prior on $C \in [-1, 1]$.

Figure \ref{fig:corotation_classes} shows the results. For the three companion classes, I find
$C_\mathrm{planet} = 0.43 \pm 0.09$, $C_\mathrm{BD} = 0.02 \pm 0.11$, and $C_\mathrm{star} = 0.24 \pm 0.12$.
The excess of co-rotating planet-hosting systems is highly significant, with a probability of $p < 2\times 10^{-5}$ that these counts could be produced by an isotropic distribution of inner and outer orbits.
A small (2$\sigma$, $p = 0.02$) excess of co-rotating systems is also seen for systems where the inner companion is a low-mass star.

\subsection{Validation}

One may be concerned that the co-rotation excess is strongest for stars hosting the lowest-mass companions, and that this signal may be a bias arising from low S/N orbits.
I therefore validated these results in three ways.
First, I repeated the analysis imposing a lower limit on the S/N ($a/\sigma_a$) of the measured astrometric orbit of $> 3$, 5, 7, and 10. With these cuts, there were 57/80 (71.3\%), 43/60 (71.7\%), 29/43 (67.4\%), and 18/27 (66.7\%) of co-rotating planetary systems respectively, demonstrating that the signal is present even with increasingly stringent S/N requirements.
This signal also persists even when excluding systems with nearly edge-on inner orbits (those with $|i - 90^\circ| < 2\sigma_i$), with 56/77 (72.7\%) planet hosts being co-rotating, yielding $C_\mathrm{planet} = 0.45\pm0.10$.

Second, I constructed a control sample of stars with equally small astrometric orbits as our \gold sample, but that are overluminous and therefore do not host dark, low-mass companions.
I selected stars with ``strict'' \texttt{K1A0} astrometric orbital solutions that are consistent with a dark companion mass $M_{2,\mathrm{dark}} < 120\,\Mjup$, but have $p_\mathrm{dark} < 0.1$, lying close to the stellar-twin sequence rather than the single-star main sequence in the color-magnitude diagram.
I then identified those in wide binaries using the same cuts as in Section \ref{sec:selection}.
If the co-rotation excess signal were a bias at low S/N, that bias should also be present in this control sample; but instead I measure $C = 0.06\pm0.09$, consistent with isotropy.
Even restricting this control sample to those with photocenter orbit S/N $< 5$, 16/33 (48.5\%) have co-rotating inner and outer orbits.
These overluminous hosts also serve as an additional comparison sample, representing hierarchical triple systems with the most massive inner companions, and I show their results in Figure \ref{fig:corotation_classes}.

Third, I conducted a set of injection-recovery tests.
I constructed a field binary sample from the binary catalog of \citet{GaiaEDR3_Binaries_El-Badry2021}, choosing systems at distances $d < 200$~pc and where at least one of the stars is of spectral type G9--M1.5.
I matched each astrometric host star in the \gold binary sample to five stars in the field binary sample, using the Mahalanobis distance to select matches with similar $M_G$, $G_\mathrm{BP}-G_\mathrm{RP}$ color, distance, companion projected separation $s$ and contrast ratio $\Delta G$.
I injected the corresponding astrometric orbit, rotated randomly in space, into the matched stars' \Gaia DR4 epoch astrometry, and fitted the synthetic data using the procedure described in Section \ref{sec:inclination_distribution}.
The results of these orbit fits were then used to compute $C$, which was consistent with isotropy for all three companion classes in this synthetic sample.
While this orbit-fitting procedure is not identical to that used by the \Gaia Data Processing and Analysis Consortium (DPAC), this test provides additional confidence that the excess of co-rotating planet host systems is a robust detection.


\subsection{Dependence on Outer Separation}

\begin{figure}
    \centering
    \includegraphics[width=\linewidth]{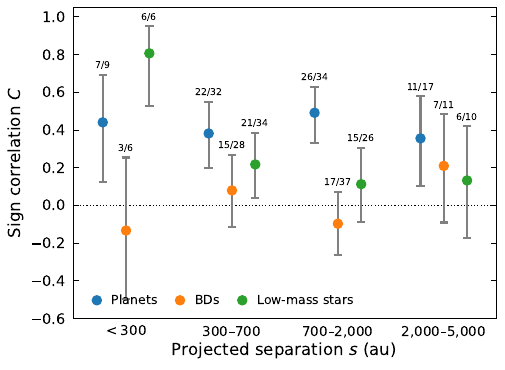}
    \caption{Sign correlation statistic as a function of projected separation $s$ of the outer orbit. The co-rotation excess for giant planets persists across a wide range of outer separations, while for low-mass stars this signal is concentrated at small outer separations.}
    \label{fig:corotation_separation}
\end{figure}

In this section, I investigate the dependence of the co-rotation excess signal on the separation of the outer orbit (Figure \ref{fig:corotation_separation}). 
For the systems hosting inner low-mass stellar companions, much of the signal comes from those with outer separations $s_\mathrm{out} < 300$~AU, where all six have co-rotating inner and outer orbits.
When those are removed, the sign-correlation statistic is only $1.5\sigma$ away from isotropy ($C_\mathrm{star} = 0.17\pm0.12$). 
This preference for alignment when the outer separation is small is consistent with previous studies of hierarchical triple stellar systems. 
\citet{Tokovinin2026} measured $C = 0.56\pm 0.10$ for triple systems with outer separations $< 300$~AU, steadily falling to zero for more widely-separated triples, while
\citet{Shariat2025} also found a preference for alignment when $s_\mathrm{out} \lesssim 100$~AU.
Wide stellar binaries that form at distances greater than a few hundred AU are thought to be the result of turbulent core fragmentation, so the various components should have uncorrelated directions of angular momenta \citep{Offner2016,Lee2019a}.
This would explain why the inner and outer orbits of triple systems tend toward isotropy for large outer separations \citep[e.g.,][]{Tokovinin2017,Hwang2023}.
The aligned systems at smaller separations may have formed through disk fragmentation, which may impart a common angular momentum direction and hence orbital alignment, but this is thought to operate only within $s \lesssim 500$~AU \citep{Offner2023}.

In contrast, the systems containing inner planetary-mass companions remained aligned even for outer separations out to 2{,}000~AU, and perhaps to the 5{,}000~AU limit of our sample, but there are too few systems in the final bin for a statistically secure measurement.
This can be compared with the results of \citet{Christian2022,Christian2025}, who found that small, transiting planets tend to be aligned with their wide binary stellar companions only for outer binary separations $s_\mathrm{outer} < 700$~AU, whereas this study finds a robust enhancement in aligned systems beyond that, with $C_\mathrm{planet} = 0.46^{+0.12}_{-0.13}$ for outer separations $s_\mathrm{outer} > 700$~AU.
One important difference is that those studies used small planets with $P_\mathrm{orb} \lesssim 30$~days, whereas the planetary companions in this sample have masses and orbital periods two orders of magnitude larger.

\subsection{Dependence on Inner Companion Mass}

\begin{figure}
    \centering
    \includegraphics[width=\linewidth]{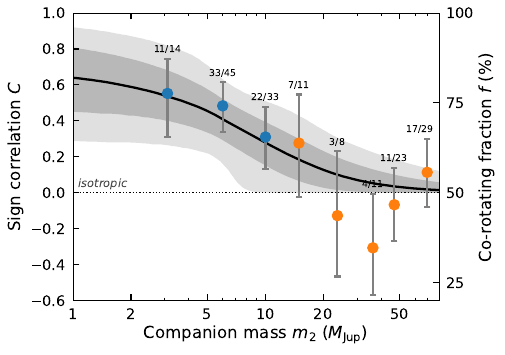}
    \caption{Sign correlation statistic in bins of inner companion mass. I modeled the population assuming $C$ takes on a logistic shape as a function of companion mass. The black line shows the median of the posterior samples, while the gray shaded region shows the 1$\sigma$ and 2$\sigma$ confidence intervals.}
    \label{fig:corotation_mass}
\end{figure}

In Figure \ref{fig:corotation_classes}, the inner companions are categorized as planets, brown dwarfs, and low-mass stars according to the deuterium- and hydrogen-burning limits of 13\,\Mjup and 80\,\Mjup respectively.
If the dichotomy in inclination distributions is indeed the result of different formation pathways creating giant planets and brown dwarfs, then the transition from a relatively aligned to isotropic population may tell us where these two populations are divided.
I modeled $C$ as a logistic function of the companion mass:
\begin{equation}
    C(m_2) = \frac{C_\mathrm{low}}{1 + \exp\left[(\log_{10}{m_2} - \log_{10}m_c)/w\right]},
\end{equation}
where $m_c$ is the transition midpoint and $1/w$ is the logistic growth rate.
Here, it is assumed that the mutual inclinations are isotropic ($C_\mathrm{high} = 0$) for large inner companion masses, and the sign correlation statistic plateaus at $C_\mathrm{low}$ at low companion masses.
I inserted this functional form into the likelihood (\ref{eq:c_likelihood}), and adopted uniform priors on $C_\mathrm{low}$, $m_c$, and $w$.
I then used the Markov Chain Monte Carlo (MCMC) code \texttt{emcee} \citep{Emcee_Foreman-Mackey13} to sample the population posterior distributions for those parameters, incorporating the uncertainties on inner companion mass reported in the \Gaia catalog.

Figure \ref{fig:corotation_mass} shows the results of this fit, which finds a transition midpoint $m_c = 8.0_{-3.0}^{+8.6}\,\Mjup$ and $w = 0.25\pm0.15$~dex.
One way to define where the transition from an isotropic to a (partially) aligned distribution begins is to take the mass one characteristic width above the midpoint ($m_\mathrm{threshold} = m_c\cdot10^w$), at which point $C(m)$ has increased $1/(1+e) \approx 27\%$ of the way from isotropy toward $C_\mathrm{low}$.
This yields $m_\mathrm{threshold} = 15.0_{-6.5}^{+14.0}\,\Mjup$, consistent with the $\sim 20\,\Mjup$ threshold at which the eccentricity and host metallicity distributions appear to transition \citep{GaiaDR4_GoldSample_Segransan2026,Bowler2026}.
I also repeated this exercise assuming $C$ as a function of the mass ratio $q_\mathrm{in} = m_2/m_1$, which some recent work has suggested provides a better distinction between giant planets and brown dwarfs \citep{vanZandt2026a,Thompson2026a}. I found a threshold mass ratio of $q_\mathrm{threshold} = 1.76_{-0.75}^{+1.64}\%$, consistent with those previous works, but the limited range in host star masses in the \gold sample is too narrow to tell whether $q$ or $m_2$ is more fundamental.
A larger sample around a broader range of stellar types could in the future better pinpoint the threshold mass or mass ratio that divides these systems in their mutual inclination distribution, and serve as a distinct signature of planet or brown dwarf formation.

\section{Mutual Inclination Distribution} \label{sec:inclination_distribution}

Comparing the rotation senses of two orbits compresses all the orbital information for each system into a single bit, providing a very robust but limited measure of their relative inclinations.
In this section, I make full use of the \Gaia epoch astrometry to infer the population-level mutual inclination distributions.

For the inner orbit, I fit the \Gaia DR4 epoch astrometry with v4 of the \texttt{orbitize!} code \citep{orbitize_Blunt2020,orbitizev4_DoO2026}.
I used the \texttt{OFTeI} marginalization scheme \citep{orbitize_OFTeI_Blunt2026} implemented in \texttt{orbitize!}, imposing a log-uniform prior on the orbital period, an isotropic prior on orbit inclination (uniform in $\cos{i}$), and uniform priors on the remaining orbital parameters. I also fitted for an astrometric jitter term.
I restricted the longitude of ascending node $\Omega \in [0^\circ, 180^\circ)$ since astrometry alone cannot distinguish $(\omega, \Omega)\rightarrow (\omega + 180^\circ, \Omega + 180^\circ)$. 
I used a parallel-tempered affine-invariant MCMC sampler, \texttt{ptemcee}, to explore the posterior distributions of the fitted parameters, and checked for convergence by ensuring an effective sample size $> 1{,}000$ and a rank-normalized $\hat{R}$ statistic $< 1.01$ \citep{Rhat_Vehtari2021}.
I also verified that the inferred parameters for all 250 systems were consistent with those from the \texttt{OrbitalAlternative} solutions reported in the \Gaia DR4 catalog.

For the outer orbit, I used the \texttt{lofti\_gaia} package \citep{LOFTI_Pearce2020}, modified to work with \Gaia DR4 data.
For uniformity, I only used relative positions and proper motion measurements and did not use \Gaia relative radial-velocity measurements for the few cases in which they were available.
LOFTI uses rejection sampling to generate samples from the posterior probability distribution.
Similar to the priors used on the inner orbit, I imposed a log-uniform prior on semimajor axis and uniform priors on the other orbital parameters, except for the eccentricity, where I imposed a thermal prior $\pi(e)\propto e$, as has been observed for wide stellar binaries with separations of 100s--1000s of AU \citep{Tokovinin2016,Hwang2022}.

To compute the mutual inclination for each system, I drew 3{,}000 samples independently from the posterior distributions corresponding to each orbit.
I accounted for the node degeneracy by transforming each orbit's $(\omega, \Omega)$ to $(\omega + 180^\circ, \Omega + 180^\circ)$ with 50\% probability, and independently for the inner and outer orbits, and then computed the angle $\psi$ between the two orbit normals.
Because of the bias toward edge-on orbits when fitting low S/N astrometric data \citep[e.g.,][]{GaiaDR3_Multiplicity_Arenou2022}, I excluded systems where the inner orbit has $a/\sigma_a < 3$, although our conclusions are not altered when those systems are included (in fact, the statistical significance is strengthened).
Appendix \ref{app:example_fits} shows some representative results from this orbit-fitting procedure.

With the posterior samples for each system, I then used a hierarchical Bayesian model to infer the population distribution of mutual inclinations.
I considered three models for each class:
\begin{enumerate}
    \item an isotropic distribution, with uniform probability in $\cos{\psi}$: $g(\cos{\psi}) = \frac{1}{2}$;
    \item a von Mises-Fisher distribution about $\psi= 0$: $g(\cos{\psi}) = \mathrm{vMF}(\cos{\psi}; \kappa)$, where vMF is the von Mises-Fisher density ($\mathrm{vMF}(c;\kappa) = \kappa e^{\kappa c}/(2\sinh{\kappa})$);
    \item a mixture of those two distributions, controlled by the fraction $f$ of systems in the ``aligned'', vMF component.
\end{enumerate}
I computed the posterior probability distribution and evidence for each model by direct integration on a grid in the hyperparameters, and placed uniform priors on the fraction of aligned systems $f \sim \mathcal{U}(0,1)$ and on the characteristic width of the vMF distribution $\sigma_\psi \equiv \kappa^{-1/2} \sim \mathcal{U}(0^\circ, 60^\circ)$.

\begin{figure}
    \centering
    \includegraphics[width=\linewidth]{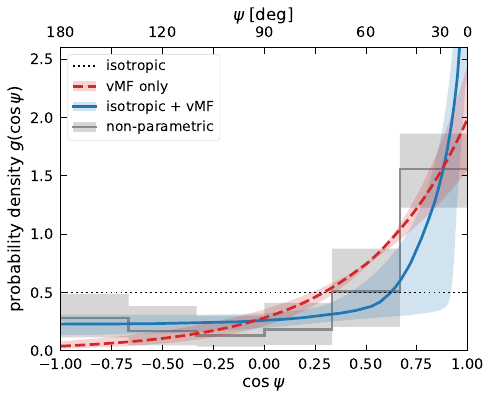}
    \includegraphics[width=\linewidth]{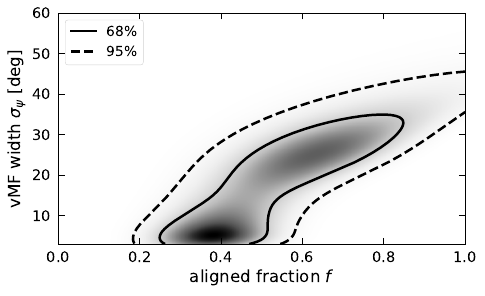}
    \caption{Top: Results from hierarchical modeling of the mutual inclination distribution of systems containing an inner giant planet. The red and blue lines show the best-fit distributions when fitting a single von Mises-Fisher distribution and a mixture model, respectively, while the shaded region shows the 1$\sigma$ confidence intervals. The gray line and shaded regions show a non-parametric model of six independent bins fitted to the population posteriors, illustrating that the peak at aligned orbits ($\cos{\psi} = 1$) is a real feature of the data.
    Bottom: Contour plot showing the 2D posterior distribution of the hyperparameters used in the mixture model. A broader vMF width can trade off against a larger aligned fraction.}
    \label{fig:population_model}
\end{figure}

For systems hosting an inner brown dwarf or low-mass star, the isotropic population models are mildly preferred, with log Bayes factor $\Delta \ln{\mathcal{Z}} = 1.2$ and $1.0$ respectively compared with the mixture model.
In contrast, for the systems hosting an inner planet, the mixture model is heavily favored over the isotropic model ($\Delta \ln{\mathcal{Z}} = 11.3$) and moderately preferred over the pure von Mises-Fisher distribution ($\Delta \ln{\mathcal{Z}} = 2.7$).
Figure \ref{fig:population_model} shows the shape of the best-fit population distributions for the planet hosts, along with a non-parametric model in which I fitted the population posteriors in six independent bins of $\cos{\psi}$.
The posterior probability distributions for the hyperparameters are broad, but indicate that the planet population includes a significant fraction ($\gtrsim 30\%$) of systems with relatively low misalignments between the inner and outer orbits ($\sigma_\psi \approx 10^\circ$--30$^\circ$).
This fraction is consistent with the co-rotation excess seen in Section \ref{sec:rotation_sense}.

\section{Discussion}

I have shown that giant planets on few-AU orbits are preferentially aligned with the orbits of wide stellar companions out to thousands of AU, unlike more massive brown dwarfs and low-mass stars with similar orbital periods.
What might be behind this trend?
The preference for alignment could be shaped by post-formation dynamics, where some mechanism either removes misaligned systems or generates an aligned population.
For example, if the inner and outer orbits are misaligned, secular perturbations from the outer stellar companion should lead to Kozai-Lidov oscillations \citep{Lidov1962,Kozai1962,Naoz2016}.
Inner giant planets that are excited to high eccentricities may then be disrupted by close encounters with the star or turned into hot Jupiters, thus preferentially removing systems that began with moderate-to-high misalignments.
However, among the surviving cool giant planets, \citet{Weldon2025} predicted a mutual inclination distribution clustered around $40^\circ$ and $140^\circ$, rather than having a strong aligned component.

Gravitational interactions with the Galactic tide could also alter the orbits of giant planets in wide binary systems. Recently, \citet{Nagpal2026} found that while the combined effect of the Galactic tide and stellar encounters preferentially disrupts systems with mutual inclinations close to 90$^\circ$, the rate of disruptions was too low to cause an appreciable difference in the inclination distribution of the remaining systems.
This mechanism would also leave a population of anti-aligned systems, which is not observed.
Furthermore, any dynamical explanation
would have to account for the relatively sharp transition in the inclination distribution from giant planets to brown dwarfs, which both have masses small enough relative to the outer stellar companion to be essentially test particles.

Instead, the most likely interpretation is that the dichotomy in mutual inclination distributions reflects different underlying formation histories.
The similarity between the brown dwarfs and low-mass stellar companions indicates that brown dwarfs form more like stars, through direct collapse from the protostellar core, leading to the same isotropic mutual inclination distribution as seen for stellar triple systems.
In planetary systems, some mechanism either before or during the protoplanetary disk stage must then be invoked to explain the alignment between planetary and wide binary orbits.

One possibility is that the wide stellar companion may be able to realign the protoplanetary disk with its orbit. Building on earlier work \citep{Lai2014,Zanazzi2018}, \citet{Gerbig2024} found that dissipation induced by disk warping while the disk is undergoing nodal recession due to the binary companion could indeed damp disk-orbit misalignments. However, they found that for outer binary separations $\gtrsim 500$~AU, massive companions ($m_3 > m_1$) or large disks are required for this mechanism to successfully realign the disk.
Thus, this mechanism is likely not responsible for the majority of systems studied here, in which the known planet orbits the more massive star and the binary separations are much wider.

The alternative explanation is that there is some primordial alignment between binary orbits and circumstellar disks, even at binary separations of several thousand AU.
Intriguingly, recent studies of disks in nearby molecular clouds have shown that disks around two stars in a wide binary are frequently aligned, out to binary separations of 6{,}000 AU \citep{Reynolds2023,Hsieh2026}. 
\citet{Hsieh2026} found that simulations of turbulent fragmentation could not reproduce these disk-disk alignments, and argued that they could be explained if the parent cores are coherent over larger scales than previously thought, or if strong magnetic fields impose preferred angular momentum directions during fragmentation.
While \citet{Hsieh2026} used this to explain the alignment between binary disks, if such large-scale coherence in angular momentum is present, it should trace the direction of the wide binary orbit, which dominates the system's angular momentum budget.
This could be confirmed in future studies investigating whether the binary orbits in these systems are also aligned with their disks.

\section{Summary}

In this Letter, I have studied the relative orientations of orbits in systems hosting an astrometrically detected inner companion at a few AU, and an outer stellar companion at 100s to 1000s of AU.
When the inner companion is a giant planet, there is a highly significant excess of co-rotating systems above the null expectation of isotropy, even for wide outer orbits.
This excess is not seen for more massive brown dwarf or low-mass stellar companions beyond outer separations of $>300$~AU.
Modeling the mutual inclinations between inner and outer orbits at a population level suggests that the planet host systems are best described by a mixture model where $\gtrsim 30\%$ form a relatively well-aligned component with characteristic width $\sigma_\psi\sim10^\circ$--$30^\circ$ and the remainder follow an isotropic distribution.

The results for low-mass stellar companions are consistent with previous studies of the alignment of hierarchical triples \citep[e.g.,][]{Tokovinin2017,Shariat2025,Tokovinin2026}.
Meanwhile, the tendency for planetary systems to be aligned with their wide binaries has also previously been seen for shorter-period transiting planets \citep{Dupuy2022,Behmard2022,Christian2022,Christian2025}, although in this sample this preference for alignment persists to much larger outer orbital separations.
The transition from an isotropic to partially aligned mutual inclination distribution occurs at a threshold mass of $m_\mathrm{threshold} = 15.0^{+14.0}_{-6.5}\,\Mjup$, close to where a similar transition in metallicity, occurrence, and eccentricity distributions also occurs \citep[e.g.,][]{Giacalone2026,GaiaDR4_GoldSample_Segransan2026,Thompson2026a,Bowler2026}.
The preferential alignment between planetary orbits and those of wide stellar companions is therefore likely a signature of planet formation within a protoplanetary disk, and the isotropic distribution observed for brown dwarf-hosting systems points to a distinct, star-like formation pathway for those objects.

\begin{acknowledgments}
S.W.Y. gratefully acknowledges support from the Heising-Simons Foundation. S.W.Y. thanks Erik Petigura, as well as the GEODES team, for helpful conversations.

This work has made use of data from the European Space Agency (ESA) mission
{\it Gaia} (\url{https://www.cosmos.esa.int/gaia}), processed by the {\it Gaia}
Data Processing and Analysis Consortium (DPAC,
\url{https://www.cosmos.esa.int/web/gaia/dpac/consortium}). Funding for the DPAC
has been provided by national institutions, in particular the institutions
participating in the {\it Gaia} Multilateral Agreement.

In the final stages of preparing this manuscript, a preprint addressing a similar topic and using the \Gaia DR4 data was posted to the arXiv (D. Dubey et al., \href{https://arxiv.org/abs/2612.28484}{arXiv:2612.28484}, posted 17 Dec 2026). The research presented here was conducted independently from that work.

Claude Opus 5.5 was used to aid in writing code used for analysis and to generate figures. All code was verified by the author. Claude Opus 5.5 was also used to proofread the final draft. No manuscript text was written by an LLM.

\end{acknowledgments}

\facilities{Gaia}

\software{\texttt{astropy} \citep{Astropy13,Astropy18,Astropy2022},  
          \texttt{astroquery} \citep{Astroquery_Ginsburg2019},
          \texttt{emcee} \citep{Emcee_Goodman10,Emcee_Foreman-Mackey13},
          \texttt{lofti\_gaia} \citep{LOFTI_Pearce2020},
          \texttt{matplotlib} \citep{Matplotlib},
          \texttt{numpy} \citep{Numpy},
          \texttt{orbitize!v4} \citep{orbitize_Blunt2020,orbitizev4_DoO2026},
          \texttt{pandas} \citep{Pandas_McKinney10,Pandas20},
          \texttt{ptemcee} \citep{ptemcee_Vousden2021}}
          


\appendix
\section{Orbit Fitting Results} \label{app:example_fits}
\begin{figure}
    \centering
    \includegraphics[width=\linewidth]{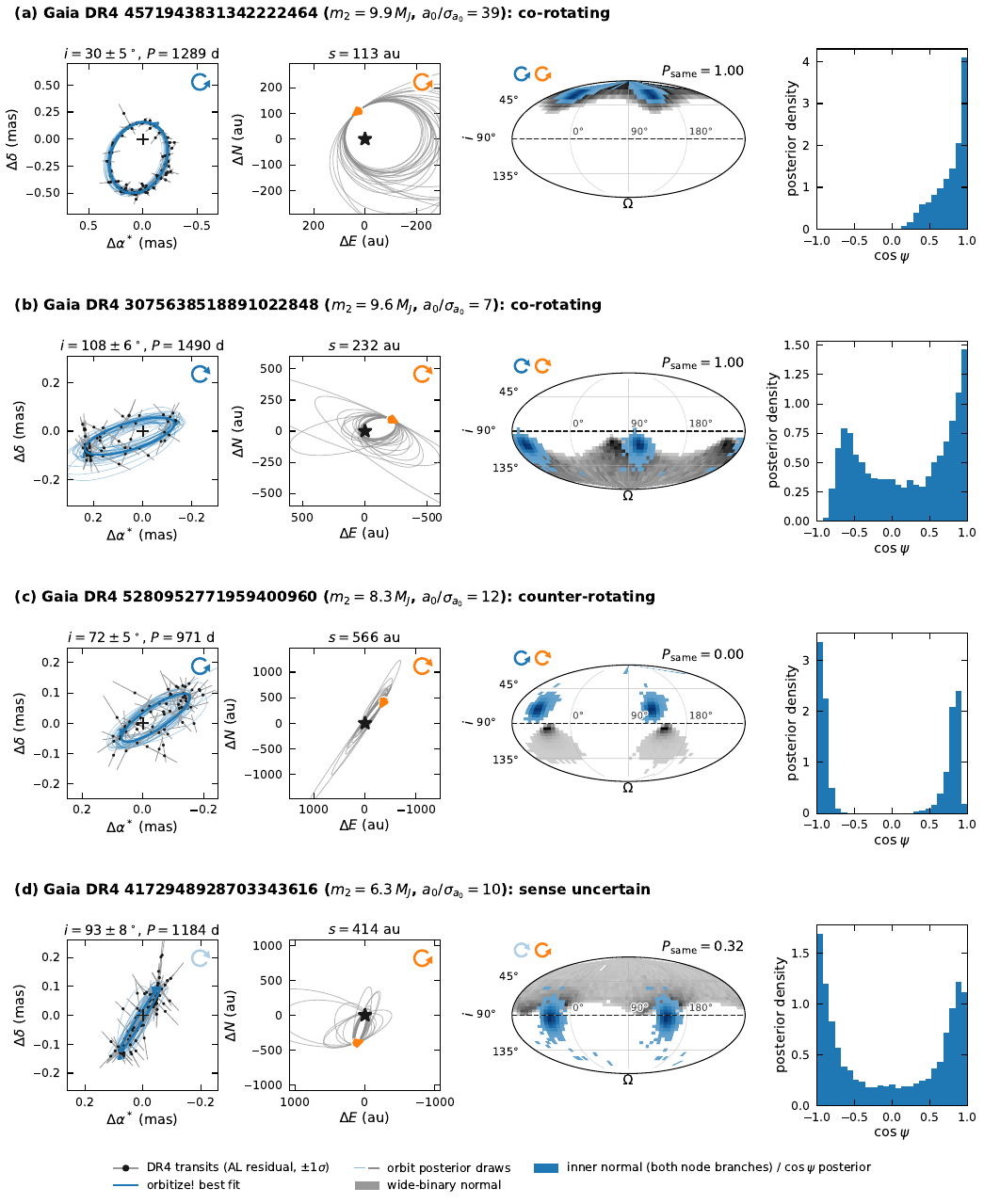}
    \caption{Example results from fitting the \Gaia DR4 epoch astrometry for the inner orbit with \texttt{orbitize!} (first column), and the relative separation and proper motion for the outer orbit with \texttt{lofti\_gaia} (second column). The blue and orange circular arrows show the sense of rotation of each system.
    The third column shows the posterior distributions for the directions of the two orbit normals on a Mollweide projection, while the rightmost column shows the posterior probability distribution for the angle between them, $\psi$.}
    \label{fig:example_fits}
\end{figure}

Figure \ref{fig:example_fits} shows representative results from the orbit-fitting procedure, using \texttt{orbitize!} for the inner orbit and \texttt{lofti\_gaia} for the outer one. The first and second columns show posterior draws for the inner and outer orbits respectively. The third column of the figure shows the posterior distribution for the direction of the respective orbit normals, demonstrating that even when one or both of the orbits are poorly constrained, the sense of rotation of each orbit is still well-measured.
The exception is for cases where an orbit is edge-on (e.g., row d), but the posteriors accurately reflect the uncertainty.
The fourth column shows the posterior distribution for the mutual inclination between orbits ($\psi$). Since astrometry alone cannot distinguish between ($\Omega,\omega$) and ($\Omega + 180^\circ$, $\omega + 180^\circ$), the distribution in $\psi$ is typically bimodal.

\bibliography{main,catalogs,software}{}
\bibliographystyle{aasjournalv7}

\end{document}